\documentclass[manuscript]{acmart}
\AtBeginDocument{%
  }

\setcopyright{none}
\begin{document}

\title{A Cross-Cultural Perspective on Human-AI Interaction for Women's Reproductive Well-Being}


\author{Azra Ismail}
\affiliation{%
  \institution{Emory University}
  \city{Atlanta}
   \state{Georgia}
  \country{USA}}
\email{azra.ismail@emory.edu}

\author{Ding Wang}
\affiliation{%
  \institution{Google Research}
  \city{Atlanta}
   \state{Georgia}
  \country{USA}
}

\author{Manvi S}
\affiliation{%
 \institution{Emory University}
 \city{Atlanta}
 \state{Georgia}
 \country{USA}}

\author{Maryam Mustafa}
\affiliation{%
  \institution{Lahore University of Management Sciences}
  \city{Lahore}
  \country{Pakistan}}




\renewcommand{\shortauthors}{Ismail et al.}

\begin{abstract}
In the Global South, accessing information regarding reproductive well-being is frequently constrained by prevailing structural and socio-cultural barriers that limit open access to information or confidential consultation. Increasingly, however, AI-based systems seek to provide non-judgmental, private interactions and offer a critical pathway for information seeking, making the systematic design of trust, competence, and emotional appropriateness paramount. Our team is undertaking a cross-national collaborative research effort to examine the aspirational characteristics of chatbot personas when women seek information regarding reproductive well-being, with a specific focus on the operationalization of emotional intelligence in human-AI interactions. We will evaluate these dynamics in real-world environments; the project will leverage existing local AI deployments across multiple regional contexts, specifically Pakistan, India, and Indonesia. Utilizing these established deployments as an empirical testbed, the project will evaluate the impact of persona traits and humanlikeness on user trust and information-seeking behavior across diverse, non-Western socio-cultural contexts.
\end{abstract}

\maketitle






\noindent\textbf{Workshop:}
CSCW 2026 -- Women's Health as Cooperative Work:
Participatory AI Across Care, Community, and Policy
(October 11, 2026).

\par\smallskip
\noindent\textbf{Proceedings index:}
\url{https://arxiv.org/abs/2611.03776}

\par\smallskip
\noindent\textbf{Assigned report number:}
\texttt{CSCW-WHCW-2026-16}

\par\medskip

\section{BACKGROUND AND RELATED WORK}
In recent years, an emerging body of literature in HCI has documented the use of Large Language Model (LLM) and conversational agents for reproductive health \cite{deva2025kya,rahman_adolescentbot_2021}. This includes chatbots used by frontline health workers and underserved communities in India \cite{ramjee2025ashabot}, by young women in Pakistan \cite{humayun2026beyond,shahnawaz2026designing}, for adolescent health in Bangladesh \cite{rahman_adolescentbot_2021}, among others. This research offers an important glimpse into how individuals across cultural contexts use and make sense of AI technologies, as well as the challenges, adaptations, and risks associated with these systems. However, an explicit cross-cultural analysis is missing in the literature. Our work builds on broader foundational literature in HCI and adjacent fields examining humanlikeness, anthropomorphism, and user desires and perception for emotionally intelligent responses during information-seeking journeys \cite{jiang2026scaffolded,li2025exploring,awasthi2023humanely,madushika_jayathilake_anthropomorphism_2026}.

Our research extends this work and fills an important gap by offering a cross-cultural analysis of HCI-AI interactions. The primary outcome of this work is a comprehensive taxonomy defining user expectations for AI systems providing information regarding reproductive well-being. The project aims to deliver research-backed response strategies that are culturally appropriate, contextually tailored, and emotionally intelligent.
This taxonomy will systematically map key categories of aspirational human-likeness, detailing both desirable and undesirable characteristics identified through user research. Additionally, it will specify the precise use cases and contexts where these characteristics are expected, appropriate, or necessary. 
The research questions we ask are as follows:
\begin{itemize}
    \item \textit{Trust \& Evaluation}: How do the human-like and emotionally intelligent features of an LLM-based chatbot influence women's evaluation of the received information, overall trust, and perception of the bot's competence in diverse cultural contexts, especially when seeking sensitive reproductive health and well-being advice?
    \item \textit{Persona \& Appropriateness}: What are the community-defined aspirational characteristics (desirable and undesirable traits), communication styles, and persona expectations for a chatbot providing sensitive health advice, and how does varying its human-likeness affect its perceived fitness for this role across different critical use cases?
    \item \textit{Risk \& Harm (Over-Empathy)}: What are the specific community-identified risks (e.g., overtrust, distrust, or perception of manipulation) associated with highly empathetic or human-like AI responses? Are we at risk of over-designing empathy at the expense of genuine care and safe information delivery?
\end{itemize}

\section{METHODS} 

We are currently conducting fieldwork involving individual semi-structured engagements: Entry Interview → Diary Study → Researcher Discussion → Deep-Dive Exit Interview. This allows for mid-course corrections based on initial data and generates earlier “research teases” for internal stakeholders. The team will launch the field research across our designated regional contexts in Pakistan, India, and Indonesia.
To ensure depth of insight and valid experiential feedback, the study will recruit a cohort of 20–25 women from each study site who are already active users of the localized chatbot deployments. 
Below, we detail each step of participant engagement:


\textbf{1. Entry Interview (15–20 minutes): }
Upon recruitment and prior to the diary study period, researchers will conduct a brief introductory session with each participant.
We will collect basic socio-demographic information (e.g., age, education level, occupation, household dynamics, and language preferences) along with their self-reported digital literacy and historical comfort level when navigating reproductive health or maternal medical questions online.

\textbf{2. Diary Study (2 Weeks): }
Following the entry interview, participants will be encouraged to continue interacting naturally with their local bot deployments. We will collect full interaction transcripts for analysis. Check-in messages will be sent to the women on days 2, 5, 7, 9, 12, and 14 (with flexibility for local adjustments) to both remind them to interact and to gather immediate, in-context feedback on their experience. The longer engagement will provide deeper insights into the user's perception of the bot's persona and competence over time.


\textbf{3. Researcher Discussion (1 Week):}
Following the diary study, the research team will hold a dedicated week of data analysis and discussion.
Researchers will look for and examine emergent themes regarding human-likeness, emotional intelligence, and trust based on the entry interviews and diary interaction transcripts.
The team will draw parallels across sites and identify key behavioral patterns unique to localized reproductive health contexts.
This analysis will directly inform the Deep-Dive Exit Interview Protocols, tailoring questions to specific instances where the women observed, expected, or reacted to human-likeness.
The interactions will provide a base for creating conversational examples (with varied tones and personas) which will act as standardized conversational prompts during the exit interviews to test participant preferences explicitly.

\textbf{4. Deep-Dive Exit Interview (60–75 minutes): }
These semi-structured, individual in-depth conversations will conclude the fieldwork. This format yields highly contextualized, private reflections on sensitive reproductive and maternal use cases (such as pregnancy medical Q\&A and hospital record-keeping). The conversation will probe the desirable and undesirable traits of chatbot personas when addressing highly sensitive topics, and also integrate explicit persona testing through live interactions.




\textbf{5. Analysis: }
To build a robust taxonomy of user expectations, the qualitative and quantitative tracking data will undergo a multi-layered analysis pipeline.
Both the qualitative diary entries (check-in responses) and full interview transcripts (entry and exit) will be analyzed using rigorous thematic analysis. The research team will map textual data visually using affinity mapping to cluster codes, expose cross-cultural patterns, and isolate broader structural themes surrounding trust, competence, and acceptable boundaries of anthropomorphism.
In tandem with human coding, the raw text from the 2-week diary entries and backend chatbot interaction transcripts will be processed through specialized computational auto-raters. These automated classifiers will systematically evaluate the text to identify and categorize user intent---unpacking exactly what the user was trying to accomplish during the exchange (e.g., urgent symptom triage, general reproductive education, private reassurance).
We will detect linguistic markers indicating where and how users sought or perceived emotional validation, companionship, or non-judgmental support within the human-AI interaction loop.
Findings from both the qualitative thematic clusters and automated behavioral metrics will be synthesized together, ensuring the resulting taxonomy is deeply grounded in empirical, practitioner-ready data.

\section{DISCUSSION \& FUTURE WORK}

Our preliminary results from interview data and chatbot interactions in India indicate that human relationships with health workers introducing the chatbot and engaging with the community over time, translated to trust and perception of the chatbot. Additionally, participants had a strong preference for a female persona, even when aware that the interaction was with a non-human system. Interactions were problem-driven rather than shaped by interactive elements, with participant engagement with the bot highest at the start, when they had the most questions, and then primarily need-based when they were dealing with a new reproductive health problem or information gap.

Findings from the study will lead to the development of a framework that can serve as an open guide for designing LLM applications for decision support, ensuring that model behavior aligns safely with localized user needs.
As an ecosystem-first initiative, the project aims to generate a cross-domain, practitioner-grounded evidence base that yields the following impacts for the broader research and development community. Planned deliverables include the following:
\begin{itemize}
    \item \textit{Establishment of Safety Standards:}
The integration of the resulting taxonomy into the deployment pipelines of open-source and localized LLM frameworks to ensure response strategies in decision-support contexts are safe, non-judgmental, and contextually appropriate.
\item \textit{Empirical Framework Adoption: }
The adoption of the project's response strategies and evaluation design by independent developers and innovation agencies building localized health-tech tools across the Global South.
\item \textit{Mitigation of Algorithmic Mismatch:} Direct reduction in user drop-off and trust failures in localized AI tools by providing a blueprint for aligning model persona traits with socio-cultural boundaries of the target demographic.
\end{itemize}



\bibliographystyle{ACM-Reference-Format}
\bibliography{sample-base}



\end{document}